\documentclass[%
superscriptaddress,
 rsi,
 aip,
amsmath,amssymb,
reprint,
floatfix
]{revtex4-2}
\usepackage{amsmath, amssymb, amscd, amsthm, amsfonts}
\usepackage{graphicx}
\usepackage{dcolumn}
\usepackage{bm}
\usepackage{lineno}

\usepackage[utf8]{inputenc}
\usepackage[T1]{fontenc}
\usepackage{etoolbox}
\usepackage{tabularx}
\usepackage{svg}
\usepackage{epstopdf}
\usepackage{multirow}
\usepackage{textcomp,mathcomp}
\usepackage{booktabs}  
\usepackage{cellspace} 
\usepackage{array}      
\usepackage{makecell}
\usepackage{cancel}
\usepackage{CJKutf8}

\usepackage{hyperref}
\hypersetup{
colorlinks=true,
linkcolor=blue,
anchorcolor=blue,
citecolor=blue} 

\usepackage{xcolor}\usepackage{xcolor} 
\usepackage{ulem,xcolor,tikz}

\makeatletter
\def\@email#1#2{%
 \endgroup
 \patchcmd{\titlejamming@produce}
  {\frontmatter@RRAPformat}
  {\frontmatter@RRAPformat{\produce@RRAP{*#1\href{mailto:#2}{#2}}}\frontmatter@RRAPformat}
  {}{}
}%
\makeatother

\preprint{AIP/123-QED}

\newcommand{\eff}{\mathrm{eff}}

\begin{document}

\title{A Pair-Consistent Differential Scheme for the Elastic Moduli of 
Concentrated Rigid-Sphere Composites}
\author{Nhan Phan-Thien (Phan Thi\d{\^{e}}n Nh\^{a}n)}
\thanks{Corresponding author: nhan@nus.edu.sg}
\affiliation{Department of Mechanical Engineering, National University of Singapore, Singapore 117575}
\affiliation{Mekong University (MKU), Vinh Long Province, Vietnam}
\author{Roger I. Tanner}
\affiliation{
School of Aerospace, Mechanical and Mechatronic Engineering, University of  Sydney, Sydney, NSW 2006 Australia}

\date{September 2026}

\begin{abstract}
The differential scheme provides a convenient continuation of dilute composite mechanics to
finite particle concentration, but its conventional form is exact only at first order in volume
fraction. For rigid, perfectly bonded spheres, we construct a minimal modification that also
reproduces the complete two-sphere coefficients of Chen and Acrivos. The correction accounts
for both direct pair interaction and the change of Poisson ratio during incremental addition.
In an incompressible matrix, the conventional scheme predicts a second-order shear coefficient
of \(35/8\), whereas the pair calculation gives 5.01; the proposed scheme recovers the latter
exactly. A separate packing factor is then introduced whose expansion begins at third order, so
that neither exact low-concentration coefficient is disturbed. Numerical results distinguish
the effect of pair consistency at moderate concentration from the common divergence of the
moduli near a prescribed jamming fraction. The construction gives a tractable route from exact
low-concentration mechanics to concentrated-composite models without an intractable
term-by-term many-particle expansion.
\vspace*{1mm} \\
To cite this paper: Phan-Thien, Nhan and Tanner, Roger I.. "A pair-consistent differential scheme for the elastic moduli of concentrated rigid-sphere composites" Transport Phenomena, vol. 1, no. 3, 2026, pp. 20260097. https://doi.org/10.1515/tp-2026-0097
\end{abstract}

\maketitle

\section{Introduction}
\label{sec:introduction}

Particulate reinforcement provides a direct means of controlling the stiffness of a composite
solid, but the relation between particle concentration and macroscopic elastic response remains
difficult to describe when the inclusions are no longer dilute.  At small concentration, the
disturbance created by an isolated ellipsoidal inclusion can be obtained from classical
elasticity, most notably through the work of Eshelby~\cite{Eshelby1957}.  At arbitrary
concentration, variational methods provide rigorous bounds on the effective moduli
\cite{HashinShtrikman1963, Milton1982, PhanthienMilton1983}, while self-consistent and mean-field constructions provide useful
estimates for particular classes of microstructure~\cite{Hill1965,MoriTanaka1973}.  These
approaches have been remarkably successful, but they do not remove the central difficulty:
particle--particle interactions become important at moderate concentration and depend on
microstructural information that is absent from the one-inclusion problem.

For an isotropic composite containing spherical inclusions, the effective bulk and shear
moduli may be expanded as
\begin{align}
 \frac{K_{\eff}}{K_0}
 &=1+a_K(\nu_0)\phi+b_K(\nu_0)\phi^2+O(\phi^3),
 \label{eq:intro_bulk_expansion}\\
 \frac{G_{\eff}}{G_0}
 &=1+a_G(\nu_0)\phi+b_G(\nu_0)\phi^2+O(\phi^3),
 \label{eq:intro_shear_expansion}
\end{align}
where $K_0$, $G_0$, and $\nu_0$ are the matrix moduli and Poisson ratio, and $\phi$ is the
particle volume fraction.  The coefficients $a_K$ and $a_G$ follow from the isolated-sphere
solution.  By contrast, $b_K$ and $b_G$ contain genuine two-particle information: they depend
on the modification of the stresslet of one sphere by another and on the pair distribution of
the particles.  Walpole~\cite{Walpole1972} and Willis and Acton~\cite{WillisActon1976}
obtained important early approximations and asymptotic results.  Chen and
Acrivos~\cite{ChenAcrivosI1978,ChenAcrivosII1978} subsequently solved the complete
two-sphere elasticity problem by a multipole expansion and evaluated the effective moduli of a
random, non-overlapping dispersion exactly through $O(\phi^2)$.  Their calculation includes
the full separation range, including the near-contact region, rather than only the leading
far-field interaction.  For rigid spheres in an incompressible matrix ($\nu_0 = 1/2$), for example, it gives
\begin{equation}
 \frac{G_{\eff}}{G_0}
 =1+\frac{5}{2}\phi+5.01\phi^2+O(\phi^3),
 \label{eq:intro_chen_acrivos_limit}
\end{equation}
with the possible error in the $\phi^2$-coefficient, here denoted by $b_G$, in the third digit.  Batchelor
and Green \cite{batchelor72} had previously reported this coefficient $b_G=5.2\pm0.3$ from the
analogous suspension problem (corresponding to the incompressible elastic limit of $\nu = 1/2$). The  
Chen--Acrivos value lies within the uncertainty interval of the
Batchelor--Green result, and differs from the Batchelor and Green value by about 3.8\%.  Chen and Acrivos attributed the difference to the approximate treatment of part of the two-sphere interaction in the earlier calculation.  We therefore use $b_G=5.01$ as the
more accurately evaluated coefficient, while regarding it as a refinement of, rather than a disagreement with, the classical Batchelor--Green result.

Direct extension of this pair calculation to successive powers of concentration is not a
practical route to the moderate- and high-concentration regime.  The coefficient of
$\phi^3$ requires three-sphere interactions together with a triplet distribution; each higher
order introduces a new many-body boundary-value problem and a higher-order distribution
function.  This rapidly becomes analytically and numerically intractable.  A useful
concentration model must therefore resum the available low-concentration information rather
than attempt to calculate the expansion term by term.

The differential scheme offers an attractive framework for such a resummation.  In this
construction, an infinitesimal quantity of the inclusion phase is introduced into the current
effective medium; the dilute inclusion solution is then used to update the effective properties,
and the process is repeated until the desired composition is reached.  Differential estimates
for elastic composites were developed and analysed by Boucher~\cite{Boucher1974},
McLaughlin~\cite{McLaughlin1977}, and Norris~\cite{Norris1985}.  The construction was later
extended to multiphase and polydisperse suspensions and particulate solids by Phan-Thien and
Pham~\cite{PhanThienPham1997}.  Its principal advantages are simplicity, a transparent
matrix--inclusion interpretation, and a coupled evolution of the bulk and shear moduli through
the changing Poisson ratio of the effective medium.

The conventional differential scheme nevertheless has a structural limitation that is central
to the present work.  Because each incremental addition uses only the dilute, one-sphere
solution, the scheme is constrained to reproduce the exact coefficient of $\phi$, but not that
of $\phi^2$.  The latter is generated internally by repeated one-particle additions and by the
evolution of the effective Poisson ratio; it is not supplied by the two-sphere problem.  If
$M$ denotes either $K$ or $G$, expansion of the conventional differential equation gives
\begin{equation}
 b_M^{\mathrm{DS}}
 =\frac{1}{2}
 \left(a_M^2+a_M+a_M'\nu_1\right),
 \label{eq:intro_ds_second_coefficient}
\end{equation}
where a prime denotes differentiation with respect to Poisson ratio and
$\nu=\nu_0+\nu_1\phi+O(\phi^2)$. {To see the origin of the three terms on the right-hand side of
Eq.~\eqref{eq:intro_ds_second_coefficient}, write the expansion generated by
the conventional differential scheme as
\begin{equation}
 \frac{M}{M_0}
 =1+a_M\phi+b_M^{\mathrm{DS}}\phi^2+O(\phi^3),
 \label{eq:intro_ds_modulus_expansion}
\end{equation}
where, in this paragraph, \(a_M\), \(a_M'\), and
\(b_M^{\mathrm{DS}}\) are evaluated at \(\nu_0\).  Taking the logarithm and
differentiating gives
\begin{align}
 \ln\frac{M}{M_0}
 &=a_M\phi+
 \left(b_M^{\mathrm{DS}}-\frac{a_M^2}{2}\right)\phi^2
 +O(\phi^3),
 \nonumber\\
 \frac{d\ln M}{d\phi}
 &=a_M+\left(2b_M^{\mathrm{DS}}-a_M^2\right)\phi
 +O(\phi^2).
 \label{eq:intro_ds_left_expansion}
\end{align}
On the other hand, from the evolving Poisson ratio we have
\begin{equation}
 a_M(\nu)
 =a_M(\nu_0)+a_M'(\nu_0)\nu_1\phi+O(\phi^2),
\end{equation}
and the geometrical denominator satisfies
\begin{equation}
 \frac{1}{1-\phi}=1+\phi+O(\phi^2).
\end{equation}
Consequently, expansion of the right-hand side of the conventional
differential equation yields
\begin{align}
 \frac{a_M(\nu)}{1-\phi}
 &=\left(a_M+a_M'\nu_1\phi\right)(1+\phi)+O(\phi^2)
 \nonumber\\
 &=a_M+\left(a_M+a_M'\nu_1\right)\phi+O(\phi^2).
 \label{eq:intro_ds_right_expansion}
\end{align}
Matching the coefficients of \(\phi\) in
Eqs.~\eqref{eq:intro_ds_left_expansion} and
\eqref{eq:intro_ds_right_expansion} gives
\begin{equation}
 2b_M^{\mathrm{DS}}-a_M^2=a_M+a_M'\nu_1,
\end{equation}
which immediately gives Eq.~\eqref{eq:intro_ds_second_coefficient}.  The term
\(a_M^2\) results from converting the logarithmic response back to
\(M/M_0\), the term \(a_M\) arises from the geometrical factor
\((1-\phi)^{-1}\), and the term \(a_M'\nu_1\) accounts for evaluation of the
dilute coefficient at the evolving Poisson ratio.  Thus all three terms are
generated by repeated one-sphere additions; none contains the complete
two-sphere interaction.
} 
There is no general reason for
$b_M^{\mathrm{DS}}$ to equal the exact pair coefficient $b_M$.  The discrepancy is especially
clear for rigid spheres in an incompressible matrix.  In that limit $a_G=5/2$ and
$\nu_1=0$, so the conventional differential scheme predicts
\begin{equation}
 b_G^{\mathrm{DS}}=\frac{35}{8}=4.375,
 \label{eq:intro_ds_incompressible_coefficient}
\end{equation}
which is appreciably smaller than the complete two-sphere value $5.01$ in
Eq.~\eqref{eq:intro_chen_acrivos_limit}.  Thus, although the conventional scheme is often
used precisely to continue dilute information to finite concentration, it begins that
continuation with an incorrect pair interaction.

The purpose of this paper is to construct a differential scheme that is consistent with the
known rigid-sphere expansion through $O(\phi^2)$.  The modification is deliberately minimal:
the classical differential equations are augmented by concentration-dependent terms whose
coefficients are determined by matching the complete Chen--Acrivos bulk and shear moduli.
The resulting coupled equations retain the incremental effective-medium structure, recover the
isolated-sphere result at $O(\phi)$, and reproduce the exact two-sphere coefficients at
$O(\phi^2)$.  No empirical parameter is introduced in enforcing this pair consistency.

Pair consistency alone does not determine the many-particle response
near the largest attainable sphere concentration.  In the absence of
a packing constraint, the differential construction formally permits
$\phi\rightarrow1$, which is geometrically inadmissible for
monodisperse rigid spheres.  We therefore
make a second, logically separate extension by introducing a packing contribution at a
prescribed concentration $\phi_J$ ($J$ for jamming).  This contribution is constructed to enter the moduli only
at $O(\phi^3)$ and higher.  It consequently leaves both exact coefficients in
Eqs.~\eqref{eq:intro_bulk_expansion} and \eqref{eq:intro_shear_expansion} unchanged, while
allowing the moduli of the rigid-particle composite to increase singularly as
$\phi\rightarrow\phi_J^-$.  Separating the pair correction from the packing closure is useful:
the former is fixed by two-sphere elasticity, whereas the latter represents many-particle
geometrical crowding and can be tested independently against experiment or numerical
microstructures.

The paper is organized as follows.  Section~2 summarizes the exact dilute and pair
coefficients for rigid, perfectly bonded spheres.  Section~3 derives the pair-consistent
differential equations and proves their agreement with the effective bulk and shear moduli
through $O(\phi^2)$.  Section~4 introduces the packing closure and establishes its
low-concentration and near-packing limits.  Section~5 presents numerical predictions and
comparison with available measurements, and Section~6 gives the principal conclusions and
directions for extension to finite-stiffness particles and more general microstructures.

\section{Dilute and pair mechanics}
\label{sec:pair}

Consider identical rigid spheres, perfectly bonded to an isotropic matrix, with statistically
isotropic centres and no overlap. At each stage of the differential construction, the current
medium has bulk modulus \(K\), shear modulus \(G\), and Poisson ratio (e.g., see Phan-Thien and Kim\cite{PhanThienKim1994})
\begin{equation}
 \nu=\frac{3K-2G}{2(3K+G)}.
 \label{eq:poisson}
\end{equation}
The exact dilute increments produced by rigid spheres are
\begin{equation}
 a_K(\nu)=\frac{3(1-\nu)}{1+\nu},
 \qquad
 a_G(\nu)=\frac{15(1-\nu)}{2(4-5\nu)}.
 \label{eq:dilute_coefficients}
\end{equation}
These functions, evaluated in the original matrix, give the first-order coefficients in
Eqs.~\eqref{eq:intro_bulk_expansion} and \eqref{eq:intro_shear_expansion}.

For the random, non-overlapping pair distribution used by Chen and
Acrivos~\cite{ChenAcrivosI1978,ChenAcrivosII1978}, their numerical results can be written
\begin{equation}
 b_K(\nu)=a_K(\nu)H_1(\nu),\qquad
 b_G(\nu)=a_G(\nu)H_2(\nu),
 \label{eq:pair_coefficients}
\end{equation}
where \(H_1\) and \(H_2\) contain the complete two-sphere interaction. Values digitized
from their tabulation are given in Table~\ref{tab:pair_functions}; interpolation is used below.
The displayed precision should not be interpreted as exceeding that of the original
two-sphere calculation.

\begin{table*}[htb]
\centering
\caption{Pair functions for randomly dispersed, non-overlapping rigid spheres, digitized from
Chen and Acrivos~\cite{ChenAcrivosII1978}.}
\label{tab:pair_functions}
\small
\begin{tabular}{c|rrrrrrrrrrr}
\(\nu\)&0&.05&.10&.15&.20&.25&.30&.35&.40&.45&.50\\
\hline
\(H_1\)&1.370&1.358&1.344&1.329&1.312&1.294&1.268&1.231&1.183&1.116&1.000\\
\(H_2\)&1.414&1.424&1.437&1.453&1.476&1.505&1.543&1.594&1.671&1.793&2.004
\end{tabular}
\end{table*}

At \(\nu_0=0.30\),
\begin{align}
 a_K&=1.61538,\qquad a_G=2.10000,\nonumber \\
 b_K&=2.04831,\qquad b_G=3.24030.
 \label{eq:pair_example}
\end{align}
Thus
\begin{align}
 K_{\eff}/K_0&=1+1.61538\phi+2.04831\phi^2+O(\phi^3),\\
 G_{\eff}/G_0&=1+2.10000\phi+3.24030\phi^2+O(\phi^3).
\end{align}
The near-contact contribution is part of these second-order coefficients and cannot be
reconstructed from the isolated-sphere solution.

\section{Pair-consistent differential scheme}
\label{sec:scheme}

\subsection{Second-order content of the conventional scheme}

The construction of the conventional differential scheme is most easily seen by considering
the composite at an intermediate particle fraction \(\phi\). Let its current total volume be
\(V\), and add an infinitesimal particle volume \(dV_p\). The new particle fraction is
\begin{equation}
 \phi+d\phi=\frac{\phi V+dV_p}{V+dV_p}.
 \label{eq:incremental_phi}
\end{equation}
On retaining only terms linear in \(dV_p/V\), this relation becomes
\begin{equation}
 d\phi=(1-\phi)\frac{dV_p}{V},
 \qquad
 \frac{dV_p}{V}=\frac{d\phi}{1-\phi}.
 \label{eq:differential_replacement}
\end{equation}
Thus, as the composite becomes more concentrated, a prescribed increase \(d\phi\) requires
an increment \(dV_p/V\) larger by the factor \((1-\phi)^{-1}\). This purely geometrical
conversion is the origin of the denominator in the differential equations.

The central approximation is now made: the composite already formed at concentration \(\phi\)
is replaced by a homogeneous effective medium with its current moduli \(K(\phi)\) and
\(G(\phi)\). The newly added particles are dilute with respect to this current medium.
Consequently, the isolated-sphere solution gives, to first order in the incremental
concentration \(dV_p/V\),
\begin{equation}
 \frac{dK}{K}=a_K(\nu)\frac{dV_p}{V},
 \qquad
 \frac{dG}{G}=a_G(\nu)\frac{dV_p}{V}.
 \label{eq:incremental_dilute_response}
\end{equation}
Combining Eqs.~\eqref{eq:differential_replacement} and
\eqref{eq:incremental_dilute_response} gives the conventional differential equations
\begin{equation}
 \frac{d\ln K}{d\phi}=\frac{a_K(\nu)}{1-\phi},
 \qquad
 \frac{d\ln G}{d\phi}=\frac{a_G(\nu)}{1-\phi},
 \label{eq:conventional_ds}
\end{equation}
with \(K(0)=K_0\), \(G(0)=G_0\), and \(\nu\) given by
Eq.~\eqref{eq:poisson}.

It is important that \(a_K\) and \(a_G\) are evaluated at the current Poisson ratio,
rather than at its initial value \(\nu_0\). The bulk and shear equations are therefore
coupled, even though each incremental step uses a dilute result. The scheme retains the
history of repeated additions through the evolving values of \(K\), \(G\), and \(\nu\).
However, the newly added increment contains only one-sphere information. This is precisely
why the conventional differential scheme reproduces the exact first-order coefficient but
does not, in general, reproduce the exact pair coefficient.


{
The first-order change of Poisson ratio follows directly from the dilute
increments of the bulk and shear moduli.  To show this, consider a current
effective medium with moduli \(K\) and \(G\), Poisson ratio \(\nu\), and
modulus ratio
\begin{equation}
 r=\frac{K}{G}.
\end{equation}
Introduce an infinitesimal local particle fraction \(d\epsilon\) into this
medium.  The dilute rigid-sphere solution gives
\begin{equation}
 \frac{dK}{K}=a_K(\nu)\,d\epsilon,
 \qquad
 \frac{dG}{G}=a_G(\nu)\,d\epsilon.
 \label{eq:local_dilute_modulus_increments}
\end{equation}
It follows that
\begin{equation}
 \frac{d\ln r}{d\epsilon}
 =\frac{d\ln K}{d\epsilon}-\frac{d\ln G}{d\epsilon}
 =a_K(\nu)-a_G(\nu).
 \label{eq:local_modulus_ratio_increment}
\end{equation}
For an isotropic elastic medium, the relation between \(r\) and \(\nu\) is
\begin{equation}
 r=\frac{K}{G}=\frac{2(1+\nu)}{3(1-2\nu)}.
 \label{eq:modulus_ratio_poisson}
\end{equation}
Taking its logarithmic derivative gives
\begin{align}
 \frac{d\ln r}{d\nu}
 &=\frac{1}{1+\nu}+\frac{2}{1-2\nu}
 \nonumber\\
 &=\frac{3}{(1+\nu)(1-2\nu)}.
 \label{eq:modulus_ratio_poisson_derivative}
\end{align}
Combining Eqs.~\eqref{eq:local_modulus_ratio_increment} and
\eqref{eq:modulus_ratio_poisson_derivative} therefore yields
\begin{equation}
 \frac{d\nu}{d\epsilon}
 =\frac{(1+\nu)(1-2\nu)}{3}
 \left[a_K(\nu)-a_G(\nu)\right].
 \label{eq:local_poisson_increment_general}
\end{equation}
Using the dilute coefficients in Eq.~\eqref{eq:dilute_coefficients}, their
difference is
\begin{align}
 a_K-a_G
 &=(1-\nu)
 \left[
 \frac{3}{1+\nu}-\frac{15}{2(4-5\nu)}
 \right]
 \nonumber\\
 &=\frac{9(1-\nu)(1-5\nu)}
 {2(1+\nu)(4-5\nu)}.
 \label{eq:dilute_coefficient_difference}
\end{align}
Substitution into Eq.~\eqref{eq:local_poisson_increment_general} gives
\begin{equation}
 \frac{d\nu}{d\epsilon}
 =\frac{3(1-\nu)(1-2\nu)(1-5\nu)}
 {2(4-5\nu)}.
\end{equation}
It is convenient to denote this local dilute-response coefficient by
\begin{equation}
 \mathcal{N}(\nu)
 \equiv
 \frac{3(1-\nu)(1-2\nu)(1-5\nu)}
 {2(4-5\nu)}.
 \label{eq:poisson_evolution_function}
\end{equation}
Thus, \(\mathcal{N}(\nu)\) is not an additional constitutive assumption: it
is fixed completely by the difference between the dilute bulk and shear
increments.

For the differential construction,
\(d\epsilon=d\phi/(1-\phi)\).  At the initial state \(\phi=0\), this gives
\(d\epsilon=d\phi\), and hence
\begin{align}
 \nu&=\nu_0+\nu_1\phi+O(\phi^2),
 \nonumber\\
 \nu_1&=\left.\frac{d\nu}{d\phi}\right|_{\phi=0}
 =\mathcal{N}(\nu_0).
 \label{eq:nu1}
\end{align}
Here \(\nu_1\) denotes the coefficient evaluated at the initial matrix
Poisson ratio, whereas \(\mathcal{N}(\nu)\) denotes the corresponding local
dilute-response function evaluated at the Poisson ratio of the current
effective medium.  Once the pair corrections are included at finite
concentration, the full evolution of \(\nu(\phi)\) is determined by the two
coupled equations for \(K\) and \(G\); \(\mathcal{N}(\nu)\) enters the
construction only as the local first-order response required in the
second-order matching.
}

\begin{figure*}[htbp]
\centering
\includegraphics[width=\textwidth]{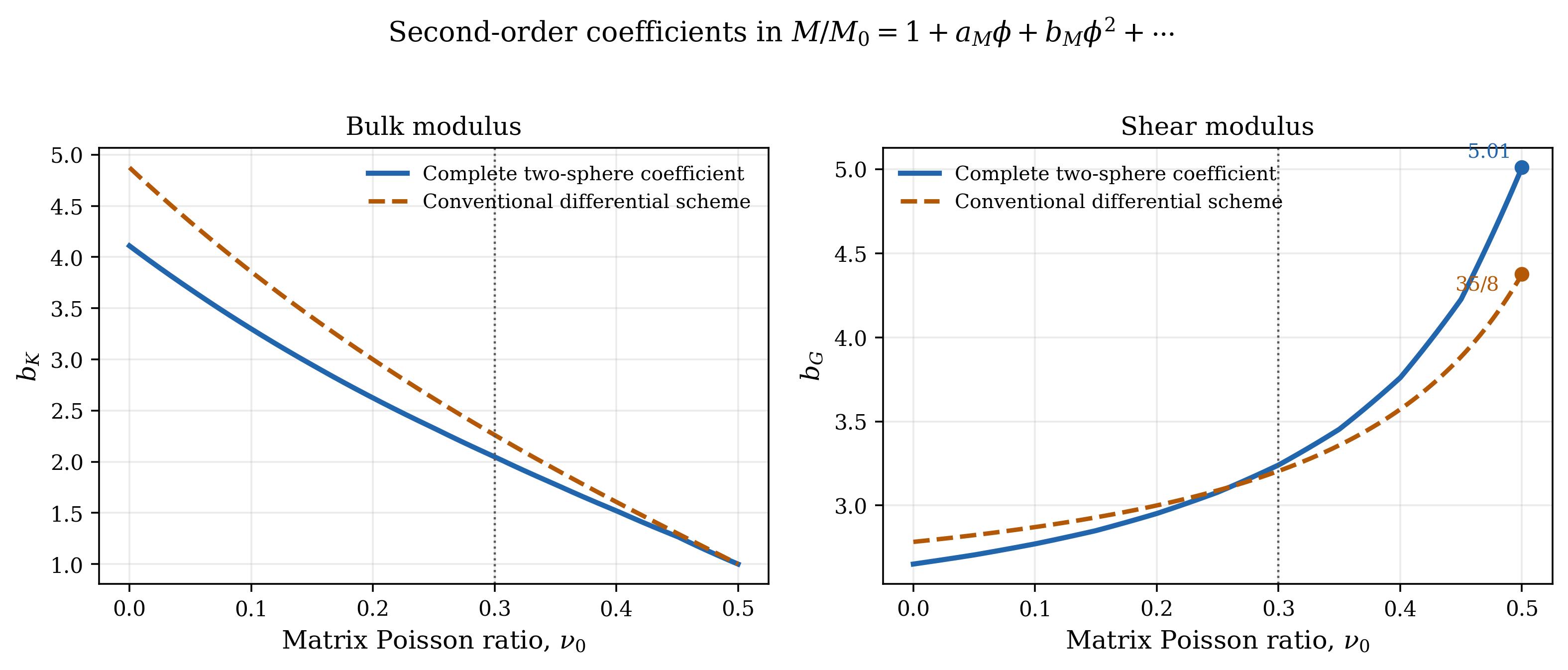}
\caption{Exact two-sphere coefficients and coefficients generated by the conventional
differential scheme. The discrepancy changes with matrix Poisson ratio and differs between
bulk and shear response.}
\label{fig:second_order}
\end{figure*}

Thus, the conventional scheme generally imposes its own second-order coefficient.
{ For illustration, consider a matrix with initial Poisson ratio
\(\nu_0=0.30\). Evaluating the coefficient functions in
Eqs.~\eqref{eq:dilute_coefficients} and
\eqref{eq:pair_coefficients} at \(\nu=\nu_0=0.30\) gives
}
\(b_K^{\mathrm{DS}}=2.26154\) and \(b_G^{\mathrm{DS}}=3.20460\), compared with the
pair values 2.04831 and 3.24030. It overpredicts the pair bulk coefficient but slightly
underpredicts the shear coefficient. At \(\nu_0=1/2\), the shear mismatch remains:
\(b_G^{\mathrm{DS}}=35/8\) instead of 5.01.

\subsection{Minimal pair correction}
\begin{figure*}[htbp]
\centering
\includegraphics[width=\textwidth]{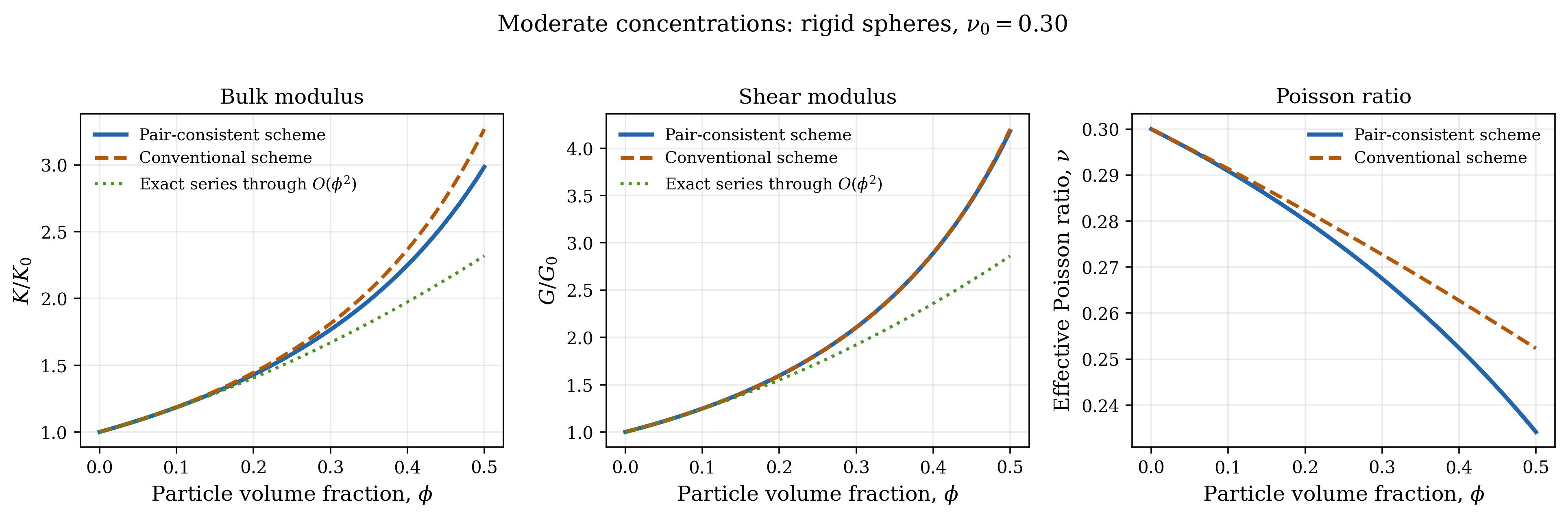}
\caption{Bulk modulus, shear modulus, and Poisson ratio for \(\nu_0=0.30\). The
pair-consistent scheme is compared with the conventional scheme and the exact series truncated
after \(O(\phi^2)\). The truncated series is a low-concentration benchmark, not a
finite-concentration closure.}
\label{fig:moderate}
\end{figure*}

The lowest-order modification capable of replacing the internally generated coefficients by
the complete pair values is
\begin{align}
 \frac{d\ln K}{d\phi}
 &=\frac{a_K(\nu)+c_K(\nu)\phi}{1-\phi},
 \nonumber \\
 \frac{d\ln G}{d\phi}
 &=\frac{a_G(\nu)+c_G(\nu)\phi}{1-\phi}.
 \label{eq:pair_ds}
\end{align}
The correction is proportional to \(\phi\), and hence does not affect the isolated-sphere
coefficient. Expanding Eq.~\eqref{eq:pair_ds} and matching the exact pair expansion determines
the correction uniquely:
\begin{align}
 c_M(\nu)
 &=2b_M(\nu)-a_M^2(\nu)-a_M(\nu)
   -a_M'(\nu)\mathcal{N}(\nu) \nonumber\\
 &=2\left[b_M(\nu)-b_M^{\mathrm{DS}}(\nu)\right].
 \label{eq:general_correction}
\end{align}
Using Eq.~\eqref{eq:pair_coefficients},
\begin{align}
 c_K(\nu)
 &=a_K\left(2H_1-a_K-1\right)
   +\frac{6\mathcal{N}(\nu)}{(1+\nu)^2},
 \label{eq:cK}\\
 c_G(\nu)
 &=a_G\left(2H_2-a_G-1\right)
   -\frac{15\mathcal{N}(\nu)}{2(4-5\nu)^2}.
 \label{eq:cG}
\end{align}
Here, \(\mathcal{N}(\nu)\) is evaluated at the Poisson ratio of the current
effective medium.  At \(\nu_0=0.30\),
\begin{equation}
 \nu_1=\mathcal{N}(0.30)=-0.0840,\;
 c_K=-0.42646,\; c_G=0.07140.
\end{equation}

Complete pair mechanics therefore reduces the bulk growth generated by repeated one-sphere
additions but increases the shear growth for this matrix.

Substitution of Eq.~\eqref{eq:general_correction} into the expansion of
Eq.~\eqref{eq:pair_ds} immediately yields \(b_M\); hence the solution is exact through
\(O(\phi^2)\) for both moduli. No adjustable constant is used. At higher orders, the
equations constitute a resummation based on the known one- and two-particle mechanics, not a
claim of exact many-sphere mechanics.

{
For an incompressible matrix, the limiting values are
\(a_K=1\), \(b_K=H_1(1/2)=1\), and \(c_K=0\), while
\(a_G=5/2\), \(b_G=5.01\), and \(c_G=1.27\).  Moreover,
\(\mathcal{N}(1/2)=0\), so that \(\nu=1/2\) remains fixed.  The two
pair-consistent equations therefore reduce to
\begin{equation}
 \frac{d\ln K}{d\phi}=\frac{1}{1-\phi},\qquad
 \frac{d\ln G}{d\phi}=\frac{5/2+1.27\phi}{1-\phi}.
 \label{eq:incompressible_differential_equations}
\end{equation}
For the shear modulus, the right-hand side may be decomposed as
\begin{equation}
 \frac{5/2+1.27\phi}{1-\phi}
 =\frac{3.77}{1-\phi}-1.27.
 \label{eq:incompressible_partial_fraction}
\end{equation}
Integration from \(0\) to \(\phi\), using \(K(0)=K_0\) and
\(G(0)=G_0\), gives
\begin{align}
 \ln\frac{K}{K_0}&=-\ln(1-\phi),\nonumber\\
 \ln\frac{G}{G_0}&=-3.77\ln(1-\phi)-1.27\phi.
 \label{eq:incompressible_integrated_log}
\end{align}
Hence
\begin{equation}
 \frac{K_{\mathrm{PC}}}{K_0}=(1-\phi)^{-1},\;
 \frac{G_{\mathrm{PC}}}{G_0}
 =(1-\phi)^{-3.77}\exp(-1.27\phi).
 \label{eq:incompressible_solution}
\end{equation}
The bulk-modulus expression is understood as the normalized limit
\(\nu_0\to1/2^-\).  In the strictly incompressible problem, both \(K_0\)
and the dimensional effective bulk modulus are infinite, although their formal
ratio has the finite concentration dependence shown above.  The shear-modulus
expansion is \(1+2.5\phi+5.01\phi^2+O(\phi^3)\), whereas the conventional
result \((1-\phi)^{-2.5}\) has the coefficient \(35/8\).
}

\section{Packing extension}
\label{sec:packing}

Pair consistency does not determine the many-particle crowding near the largest attainable
sphere concentration. Moreover, a universal random close-packing fraction is not rigorously
defined; it depends on preparation and microstructural constraints
\cite{TorquatoTruskettDebenedetti2000}. We therefore regard the maximum packing volume fraction \(\phi_J\) as a measurable property of the assembly.

To introduce a divergence without disturbing either exact low-concentration coefficient, add
the same packing rate to both logarithmic modulus equations:
\begin{align}
 \frac{d\ln K}{d\phi}
 &=\frac{a_K+c_K\phi}{1-\phi}+R_J(\phi),\\
 \frac{d\ln G}{d\phi}
 &=\frac{a_G+c_G\phi}{1-\phi}+R_J(\phi),
 \label{eq:full_scheme}\\
 R_J(\phi)&=\frac{p\phi^2}{\phi_J^2(\phi_J-\phi)}.
 \label{eq:packing_rate}
\end{align}
The packing rate $R_J(\phi)$ is a closure rather than a consequence of the two-sphere calculation.  Its particular rational form is the
lowest-order choice that begins at $O(\phi^2)$ and possesses a simple
pole at $\phi_J$.  Consequently, the integrated packing factor begins
at $O(\phi^3)$ and does not alter either known dilute coefficient.
The parameter $p$ is the residue of the pole and hence the exponent
of the near-packing modulus divergence.  Neither $\phi_J$ nor $p$ is
determined by pair consistency.  The value $p=2$ used in Table~\ref{tab:numerical} and
Fig.~\ref{fig:packing} is illustrative and is not fitted to a
particular elastic composite. Determination of $p$ requires near-packing elastic data
or an independent asymptotic analysis of the narrow matrix regions
between neighboring particles.

Now writing \(x=\phi/\phi_J\), integration gives the common factor
\begin{equation}
 A_J(\phi)
 =(1-x)^{-p}\exp\left[-p\left(x+\frac{x^2}{2}\right)\right],
 \label{eq:packing_factor}
\end{equation}
and hence
\begin{equation}
 K=A_JK_{\mathrm{PC}},\qquad G=A_JG_{\mathrm{PC}}.
 \label{eq:factorized_solution}
\end{equation}
At low concentration,
\begin{equation}
 \ln A_J=p\left(\frac{x^3}{3}+\frac{x^4}{4}+\cdots\right),
\end{equation}
which proves that \(A_J=1+O(\phi^3)\). Near packing,
\begin{equation}
 A_J\sim e^{-3p/2}\left(1-\frac{\phi}{\phi_J}\right)^{-p}.
 \label{eq:packing_asymptote}
\end{equation}

{
The dependence on the two packing parameters can be quantified directly.
Define
\begin{equation}
 F(x)=-\ln(1-x)-x-\frac{x^2}{2},\; x=\frac{\phi}{\phi_J},
\end{equation}
so that \(\ln A_J=pF(x)\).  Since the pair-consistent moduli do not depend
on \(p\) or \(\phi_J\), the normalized local sensitivities of either complete
modulus \(M\in\{K,G\}\) are
\begin{align}
 S_p &\equiv\frac{\partial\ln M}{\partial\ln p}
 =pF(x)=\ln A_J,
 \nonumber \\
 S_{\phi_J} &\equiv\frac{\partial\ln M}{\partial\ln\phi_J}
 =-\frac{p x^3}{1-x}.
 \label{eq:packing_sensitivities}
\end{align}
Both sensitivities vanish as \(O(x^3)\) at low concentration, consistently
with the preservation of the expansion through \(O(\phi^2)\).  In contrast,
\(S_{\phi_J}\) diverges as \(x\to1^-\), showing that uncertainty in the
jamming fraction dominates close to packing.  For the illustrative choice
\(p=2\), \((S_p,S_{\phi_J})\) equals approximately
\((0.136,-0.500)\), \((0.710,-3.375)\), and
\((1.995,-14.580)\) at \(x=0.5\), 0.75, and 0.9, respectively.
Consequently, moderate-concentration measurements constrain \(p\) and
\(\phi_J\) only weakly and with substantial correlation; their independent
identification requires measurements extending sufficiently close to the
packing regime.
}


Because the same factor multiplies \(K\) and \(G\), the closure leaves their ratio and the
pair-consistent Poisson ratio unchanged. Different bulk and shear exponents could be introduced
if measurements demonstrate systematic evolution of \(\nu\) near jamming, but those
parameters are not determined by the two-sphere calculation.

\section{Results and discussion}
\label{sec:results}

The coupled equations were integrated by a fourth-order Runge--Kutta method, using linear
interpolation of Table~\ref{tab:pair_functions}. 
The integration step was reduced by a factor of two to verify that
the tabulated moduli were unchanged to the displayed precision.
Unless stated otherwise, \(\nu_0=0.30\).
The packing illustration uses \(\phi_J=0.64\) and \(p=2\); these values demonstrate the
closure and are not fitted to a particular material.

\subsection{Moderate concentration}

Both schemes recover the same dilute slopes in Fig.~\ref{fig:moderate}. The pair-consistent
curves are tangent through second order to the Chen--Acrivos expansions, whereas the
conventional curves depart at \(O(\phi^2)\). The bulk correction is more visible at
\(\nu_0=0.30\), consistent with the negative \(c_K\). Since the relative corrections to
\(K\) and \(G\) differ, pair consistency also produces a more rapid decrease of Poisson
ratio with concentration.

\begin{table}[htbp]
\centering
\caption{Numerical predictions for \(\nu_0=0.30\). Packing columns use
\(\phi_J=0.64\) and \(p=2\).}
\label{tab:numerical}
\begin{tabular}{c|rrr|rrr}
&\multicolumn{3}{c|}{Pair-consistent}&\multicolumn{3}{c}{With packing}\\
\(\phi\)&\(K/K_0\)&\(G/G_0\)&\(\nu\)&\(K/K_0\)&\(G/G_0\)&\(\nu\)\\
\hline
.10&1.1847&1.2474&.2909&1.1881&1.2510&.2909\\
.20&1.4297&1.5955&.2802&1.4684&1.6388&.2802\\
.30&1.7661&2.1053&.2675&1.9671&2.3450&.2675\\
.40&2.2493&2.8899&.2524&3.1007&3.9839&.2524\\
.50&2.9858&4.1804&.2342&7.1042&9.9463&.2342
\end{tabular}
\end{table}

{
\begin{figure*}[htbp]
 \centering
 \includegraphics[width=\textwidth]
 {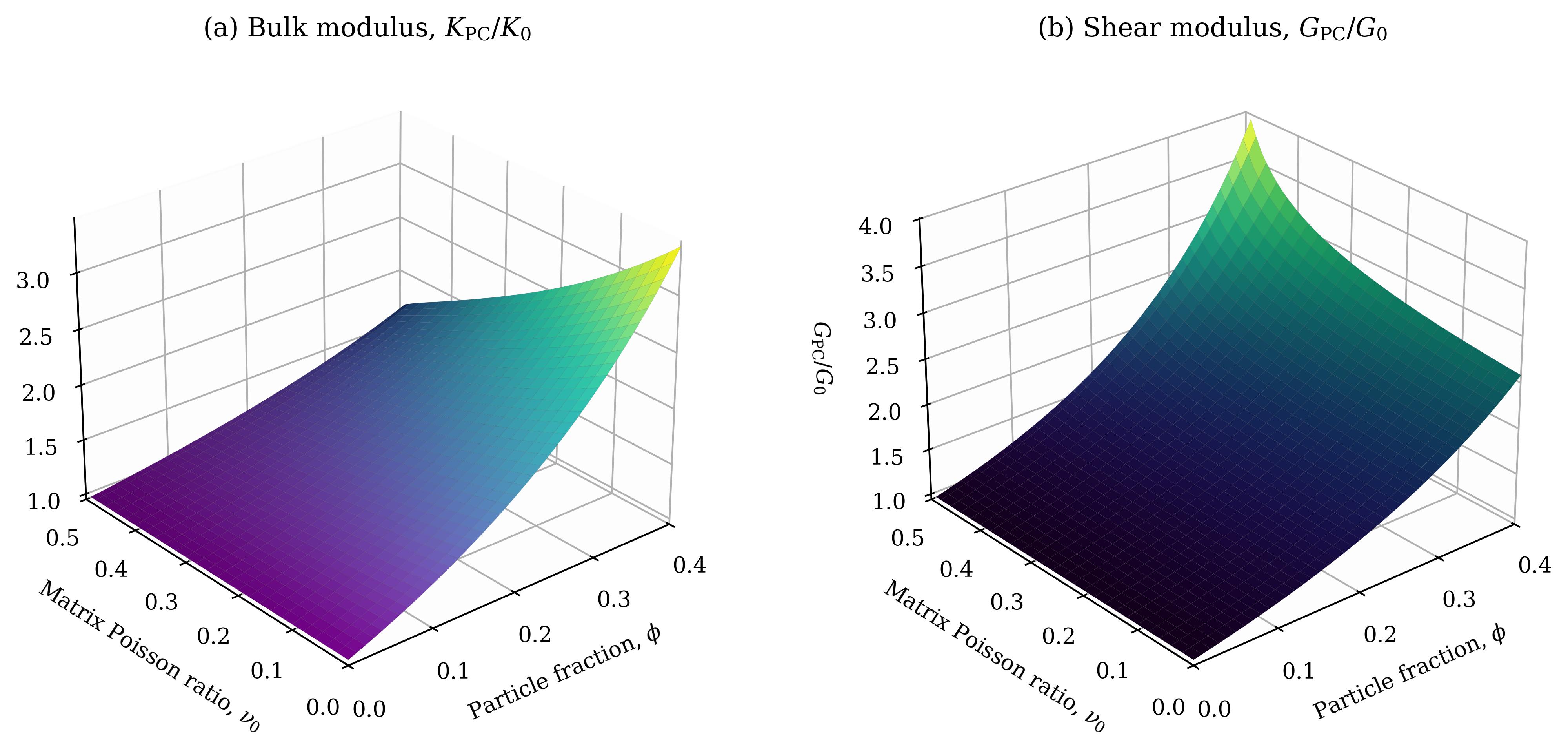}
 \caption{Pair-consistent moduli over the matrix-Poisson-ratio and particle-
 concentration ranges \(0\leq\nu_0<0.5\) and \(0\leq\phi\leq0.4\):
 (a) \(K_{\mathrm{PC}}/K_0\) and (b) \(G_{\mathrm{PC}}/G_0\).
 The open incompressible endpoint is represented numerically by
 \(\nu_0=0.49\).  The surfaces use linear interpolation of the
 Chen--Acrivos pair functions in Table~\ref{tab:pair_functions}.}
 \label{fig:moduli_surfaces}
\end{figure*}

Figure~\ref{fig:moduli_surfaces} shows that the example
\(\nu_0=0.30\) is part of a smooth family of pair-consistent predictions.
At fixed concentration, the normalized bulk reinforcement decreases as the
matrix approaches incompressibility, whereas the normalized shear
reinforcement increases.  At \(\phi=0.4\), for example,
\(K_{\mathrm{PC}}/K_0\) decreases from approximately 3.43 at
\(\nu_0=0\) to 1.70 at \(\nu_0=0.49\), while
\(G_{\mathrm{PC}}/G_0\) increases from approximately 2.58 to 3.95.
Both surfaces remain smooth over the plotted moderate-concentration range;
the singular high-concentration response enters only through the separate
packing closure.
}

\subsection{Approach to packing}

\begin{figure*}[htbp]
\centering
\includegraphics[width=\textwidth]{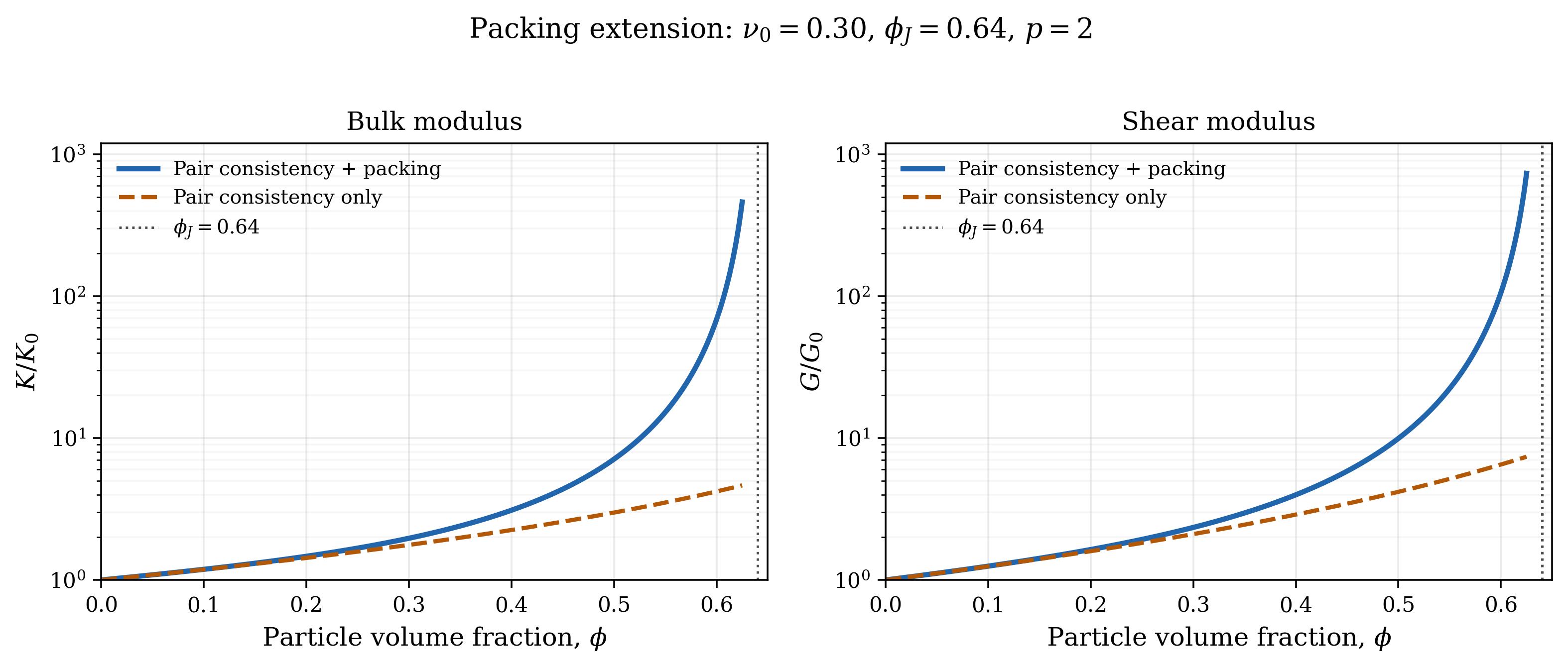}
\caption{Effect of the packing factor for \(\nu_0=0.30\), \(\phi_J=0.64\), and
\(p=2\). The logarithmic ordinate exposes the common algebraic divergence.}
\label{fig:packing}
\end{figure*}

\begin{figure*}[htbp]
 \centering
 \includegraphics[width=0.88\textwidth]
 {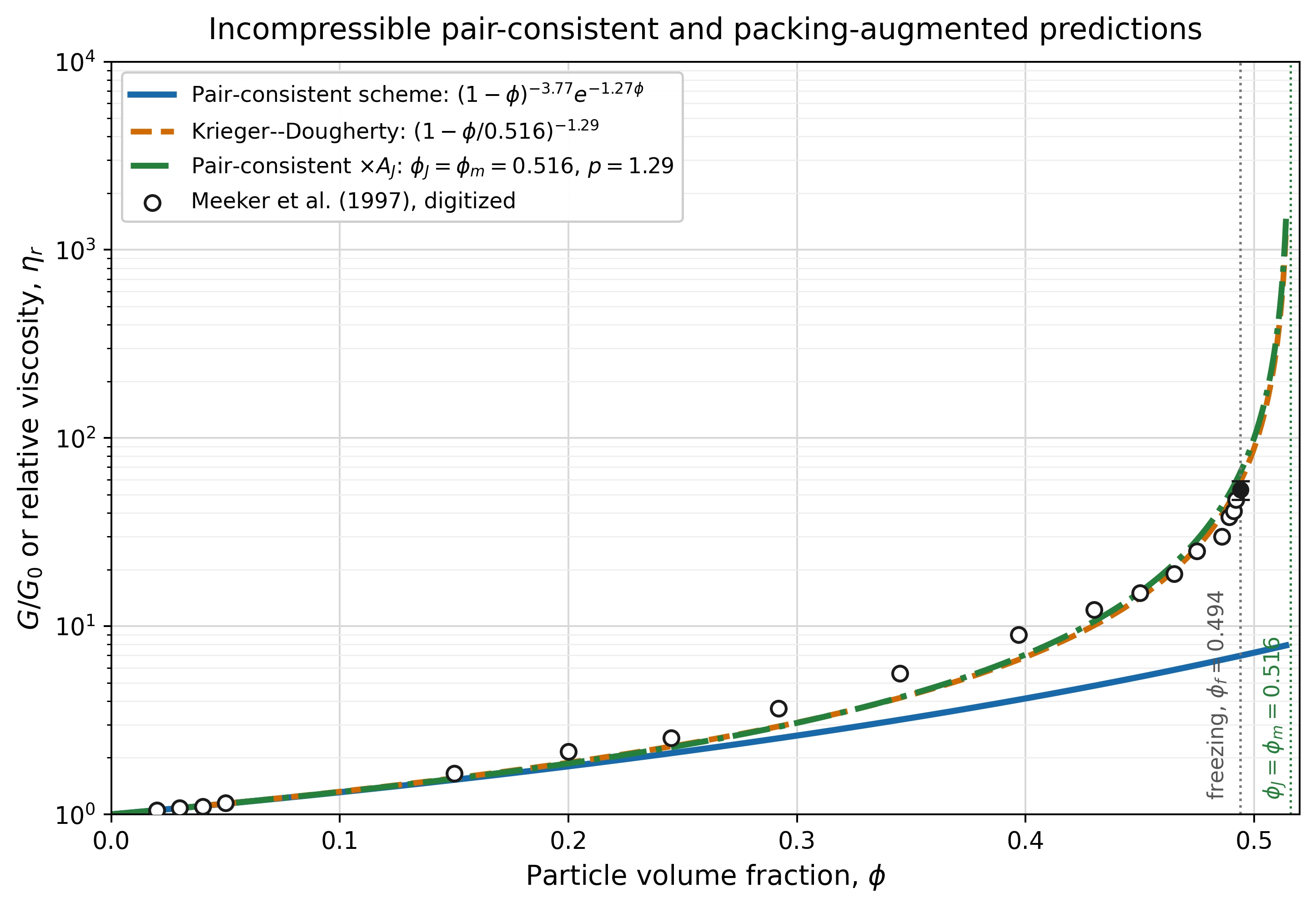}
 \caption{The pair-consistent incompressible result and its packing-augmented form, Eq.~\eqref{eq:incompressible_factorized_solution}, compared with the
 Krieger--Dougherty empirical formula and representative low-shear
 hard-sphere data digitized from Fig.~3 of Meeker, Poon, and
 Pusey~\cite{MeekerPoonPusey1997}.  The point at
 \(\phi_f=0.494\) is the reported value \(\eta_r=53\pm6\).
 The ordinate uses the formal correspondence \(G/G_0\leftrightarrow\eta_r\)
 between incompressible linear elasticity and Stokes flow.  The experimental
 points are not direct elastic-modulus measurements: low-shear colloidal
 viscosity also contains Brownian and microstructural-relaxation contributions.
 The fitted Krieger--Dougherty value \(\phi_m=0.516\) is a low-shear
 viscosity-divergence parameter and may not have the same physical interpretation of the
 geometrical packing fraction \(\phi_J\) used in the factorized
 elastic model. For this formal comparison, the packing-augmented curve uses
$\phi_J=\phi_m=0.516$ and
$p=[\eta]\phi_m=1.29$.  Thus, it has the same singularity location
and asymptotic exponent as the Krieger--Dougherty curve.  Their
residual separation reflects the pair-consistent finite-concentration
contribution and the regularizing exponential in $A_J$, rather than
different divergence parameters.  The value $\phi_J=0.516$ is used
only for this viscosity comparison and does not replace the
illustrative elastic packing value $\phi_J=0.64$ used in
Fig.~\ref{fig:packing}.}
 \label{fig:incompressible_comparison}
\end{figure*}

The factor is weak at small concentration and dominant close to \(\phi_J\), as
Fig.~\ref{fig:packing} shows. The ratio \(K/G\), and hence \(\nu\), is identical in the
pair-only and packing-augmented solutions. Thus \(p\) may be fitted from the rate of
stiffening, while an observed near-packing change in Poisson ratio directly tests the
common-factor assumption.

\subsection{Bounds and experimental comparison}

For rigid inclusions, the Hashin--Shtrikman lower estimates reduce to
\begin{equation}
 \frac{K_{\mathrm{HS}}^-}{K_0}
 =1+\frac{a_K(\nu_0)\phi}{1-\phi},\qquad
 \frac{G_{\mathrm{HS}}^-}{G_0}
 =1+\frac{a_G(\nu_0)\phi}{1-\phi}.
 \label{eq:hs_lower}
\end{equation}
At \(\nu_0=0.30\) and \(\phi=0.50\), these give 2.615 and 3.10, respectively, below
the pair-consistent predictions in Table~\ref{tab:numerical}. Bounds constrain admissibility,
whereas the pair coefficients and packing response encode a particular microstructure.

Measurements on particulate polymers and ultrasonic measurements on random particulate
composites demonstrate substantial concentration-dependent stiffening
\cite{LewisNielsen1970,KinraPetraitisDatta1980}. They should not be superposed directly on
the present rigid-sphere curves unless stiffness contrast, bonding, size distribution, porosity,
frequency, and preparation protocol are matched. Most available systems have finite-contrast
particles and often a viscoelastic matrix; normalization by the matrix modulus does not make
them equivalent to the infinite-contrast model.

A decisive validation should measure both longitudinal and transverse wave speeds, or both
bulk and shear response, on well-bonded nearly monodisperse spheres. With density \(\rho\),
ultrasonic data give \(G=\rho c_T^2\) and
\(K=\rho(c_L^2-\tfrac{4}{3}c_T^2)\). Low-concentration data test \(a_M\) and \(b_M\)
without a packing fit; moderate concentrations test the resummation; only crowding-dominated
data should determine \(\phi_J\) and \(p\). This staged comparison prevents a packing
parameter from concealing an incorrect pair coefficient.


Figure~\ref{fig:incompressible_comparison} compares
Eq.~\eqref{eq:incompressible_solution} with the Krieger--Dougherty empirical
relation
\begin{equation}
 \eta_r=
 \left(1-\frac{\phi}{\phi_m}\right)^{-[\eta]\phi_m}.
 \label{eq:krieger_dougherty}
\end{equation}
For rigid spheres, the intrinsic viscosity is \([\eta]=5/2\).
Meeker, Poon, and Pusey obtained \(\phi_m=0.516\) when this value was held
fixed in a one-parameter fit to their low-shear hard-sphere data
\cite{KriegerDougherty1959,MeekerPoonPusey1997}. Thus, the empirical curve in
Fig.~\ref{fig:incompressible_comparison} is
\[
 \eta_r=(1-\phi/0.516)^{-1.29}.
\]
For comparison with the high-concentration extension proposed here, the figure
also includes Eq.~\eqref{eq:factorized_solution} specialized to the
incompressible shear modulus:
\begin{align}
 \frac{G}{G_0}
 &=A_J(\phi)(1-\phi)^{-3.77}\exp(-1.27\phi),
 \nonumber \\
 A_J(\phi)
 &=\left(1-\frac{\phi}{\phi_J}\right)^{-p}
 \exp\left[
 -p\left(
 \frac{\phi}{\phi_J}
 +\frac{1}{2}\frac{\phi^2}{\phi_J^2}
 \right)\right],
 \label{eq:incompressible_factorized_solution}
\end{align}
with \(\phi_J=\phi_m=0.516\) and \(p=[\eta]\phi_m=1.29\), \sout{in order} to compare with Krieger--Dougherty empirical relation. 

All three curves share the Einstein coefficient at small \(\phi\). The
packing-augmented and pair-only curves also agree through \(O(\phi^2)\),
because \(A_J=1+O(\phi^3)\). 
With $\phi_J=\phi_m=0.516$ and
$p=[\eta]\phi_m=1.29$, the packing-augmented result lies close to the
Krieger--Dougherty curve.  This agreement should not be interpreted
as an independent fit, because the singularity location and exponent
have been matched deliberately.  The nontrivial difference between
the two expressions is that the present construction retains the
Chen--Acrivos coefficient $5.01$ through $O(\phi^2)$, whereas the
Krieger--Dougherty expansion gives approximately $5.55$.

At $\phi=0.494$, the packing-augmented expression gives approximately
$65.7$, compared with the Krieger--Dougherty value $58.6$ and the
measured value $53\pm6$.  The remaining discrepancy is modest and may
be consistent with Brownian relaxation or microstructural
reorganization near freezing, but these viscosity measurements cannot
identify either mechanism or directly validate an elastic packing
closure.

We do not introduce an additional concentration-dependent exponent
or structural fitting function to remove this discrepancy.  Such a
modification would add parameters not determined by the present
elastic theory.  Instead, the difference marks the boundary of the
comparison: it is consistent with microstructural reorganization near
freezing, but it cannot establish that mechanism because the
measurements are low-shear Brownian viscosities rather than direct
elastic-modulus data.

\subsection{Scope}

The present model is specific to identical rigid spheres, perfect bonding, isotropic linear
elasticity, and the random non-overlapping pair distribution underlying
Eq.~\eqref{eq:pair_coefficients}. It excludes finite stiffness contrast, aggregation,
anisotropic fabric, frictional contact, interfacial slip, and polydispersity. Each changes either
the dilute functions, pair functions, or packing closure. The modular formulation permits these
ingredients to be replaced separately. In particular, finite-contrast two-sphere data can be
inserted into Eq.~\eqref{eq:general_correction} without changing the matching argument.

\section{Conclusions}
\label{sec:conclusions}

The conventional differential scheme generates its second-order coefficient from repeated
one-sphere additions and the evolving Poisson ratio; this is generally not the complete
two-sphere coefficient. Adding \(c_K(\nu)\phi\) and \(c_G(\nu)\phi\) to the
incremental responses is the minimal correction that preserves the dilute limit and reproduces
both Chen--Acrivos pair coefficients exactly. In the incompressible limit, it recovers the
second-order shear coefficient 5.01 and gives the closed form in
Eq.~\eqref{eq:incompressible_solution}.

The packing factor is logically independent of pair matching. Its expansion begins at
\(O(\phi^3)\), leaving the exact low-concentration coefficients unchanged while producing
an algebraic divergence at a prescribed, protocol-dependent \(\phi_J\). The equations
should therefore be viewed as a controlled resummation: exact through pair order and
model-dependent thereafter. Their principal advantage is that known two-particle mechanics and
uncertain many-particle packing physics remain distinct. The next experimental priority is a
matched set of bulk and shear measurements for well-characterized, high-contrast sphere
composites. The next theoretical priority is to replace the rigid-sphere pair functions by
finite-contrast and microstructure-dependent pair data while retaining the same consistency
construction.

\bibliographystyle{unsrt}
\bibliography{References}

\end{document}